\documentclass[aps,prd,superscriptaddress,notitlepage, nofootinbib]{revtex4-2}
\usepackage{graphicx} 
\usepackage{lineno,subcaption,amsmath,amsfonts}
\usepackage{hyperref, graphicx, slashed, xcolor, bm, ulem}
\usepackage{slashed,subcaption}
\usepackage{aas_macros}

\newcommand{\dd}{{\rm d}}
\newcommand{\bx}{{\bf x}}

\newcommand{\bk}{{\bf k}}

\newcommand{\bv}{{\bf v}}
\newcommand{\bA}{{\bf A}}

\newcommand{\bJ}{{\bf J}}

\newcommand{\nn}{{\nonumber}}

\newcommand{\be}{\begin{equation}}
\newcommand{\ee}{\end{equation}}
\newcommand{\bea}{\begin{eqnarray}}
\newcommand{\eea}{\end{eqnarray}}

\begin{document}

\title{M\"ossbauer Emission Beating and Phase Modulation by Ultralight Scalar and Axion-like Dark Matter}
\author{Haoming Nie}
\email{niehm@ihep.ac.cn}
\affiliation{Institute of High Energy Physics, Chinese Academy of Sciences, Beijing, 100049, China}
\affiliation{TIANFU Cosmic Ray Research Center, Chengdu 610000, Sichuan, China}
\author{Yu Gao}
\email{gaoyu@ihep.ac.cn}
\affiliation{Institute of High Energy Physics, Chinese Academy of Sciences, Beijing, 100049, China}
\author{Wei Xu}
\email{xuw@ihep.ac.cn}
\affiliation{Institute of High Energy Physics, Chinese Academy of Sciences, Beijing, 100049, China}
\author{Huaqiao Zhang}
\email{zhanghq@ihep.ac.cn}
\affiliation{Institute of High Energy Physics, Chinese Academy of Sciences, Beijing, 100049, China}
\affiliation{University of Chinese Academy of Sciences, Beijing 101408, China}

\date{\today}

\begin{abstract}
    We investigate new detection schemes for scalar and axion-like ultralight dark matter (ULDM) modulated decay of excited M\"ossbauer nuclei. The oscillating dark matter field shifts nuclear energy levels and thereby modulates the emitted  photons. We perform a semi-quantum calculation of the modulated decay process, and the dark matter signal in the emitted photons comes in two-fold: When the photon emission depends on the photon energy, the decay rate exhibits quantum beats in the time domain that is suppressed by the dark matter mass. In addition, the phase modulation of the emitted photons can be revealed as the periodic motion of interference fringes with interferometry measurements. We propose a phase-resolving interferometry scheme, and demonstrate that the sensitivity to the scalar ULDM coupling to photon, gluon, and quark can reach $10^{-40}\text{--}10^{-20}\,\text{GeV}^{-1}$ for ULDM masses below $10^{-11}\,\text{eV}$, respectively; while the sensitivity to the axion-like ULDM coupling to nucleons can reach $10^{-12}\text{--}10^{-9}\,\text{GeV}^{-1}$ for  masses below $10^{-17}\,\text{eV}$. This study open a new avenue of phase-resolving measurement for ULDM search at high energy synchrotron photon source facilities.
\end{abstract}

\maketitle

\section{Introduction}
The microscopic nature of dark matter (DM) is one of the most significant open questions in modern physics and it grants us a window towards beyond-Standard-Model physics. Over the past decades, DM models have been tested across a vast parameter space. Although the cold dark matter paradigm successfully accounts for the formation of large-scale structure in the Universe, it faces several challenges on small scales, such as the cusp-core problem~\cite{Flores:1994gz,1994Natur.370..629M} and the ``too big to fail" problem~\cite{2011MNRAS.415L..40B,2012MNRAS.422.1203B}. Ultralight dark matter (ULDM)~\cite{Ferreira:2020fam} has been proposed to alleviate the tensions through its wavelike behavior, and has since become an active focus of DM searches. On the microscopic side, ULDM can be scalar, vector, or pseudoscalar. Pseudoscalar ULDM, commonly modeled as an axion-like particle (ALP), is motivated by the QCD axion~\cite{PQ,axionWeinberg,axionWilczek} and its  extension in many scenarios~\cite{Svrcek:2006yi}. In this paper, we mainly discuss scalar and pseudoscalar ULDM, and leave the vector case for future studies. Traditional direct-detection experiments generally lose sensitivity for masses well below $1\,\text{eV}$, motivating new experimental approaches to exploring the ULDM parameter space.

The extremely small masses of ULDM candidates imply distinctive production mechanisms in the early Universe. A well-known production mechanism for axions and ALPs is the misalignment mechanism~\cite{Preskill:1982cy,ABBOTT1983133,Dine:1982ah}. ULDM can also be produced gravitationally~\cite{Kolb:2023ydq}. An additional light field can mediate new interactions between ordinary matter, which are constrained by fifth-force and equivalence-principle tests~\cite{Smith:1999cr,Adelberger:2006dh,Schlamminger:2007ht,Wagner:2012ui,Hees:2018fpg,MICROSCOPE:2019jix,Mostepanenko:2020lqe,Qin:2022qnk}. Astrophysical observations provide further constraints on ULDM, including those from Lyman-$\alpha$ measurements~\cite{Rogers:2020ltq}, black hole superradiance~\cite{Baryakhtar:2020gao,Davoudiasl:2019nlo,Mehta:2020kwu}, and emission from astrophysical objects~\cite{Carenza:2019pxu,Bhusal:2020bvx,Buschmann:2021juv,Lella:2023bfb}. Couplings between ULDM and nuclei can modify Big Bang nucleosynthesis (BBN) and are therefore constrained by observed primordial elemental abundances~\cite{Blum:2014vsa,Stadnik:2015kia,Sibiryakov:2020eir,Bouley:2022eer}. ULDM can also modulate the frequencies of oscillators~\cite{Campbell:2021mnu} and optical cavities~\cite{Savalle:2020vgz}. Atomic clocks, in particular, are highly sensitive to variations in energy levels and provide sensitive probes of ULDM~\cite{Arvanitaki:2014faa,Hees:2016gop,Aharony:2019iad,Kennedy:2020bac,Kobayashi:2022vsf,Kim:2022ype,Sherrill:2023zah,Banerjee:2023bjc}. Atomic and molecular spectroscopy offers additional search opportunities~\cite{VanTilburg:2015oza,Antypas:2019qji,Oswald:2021vtc,Zhang:2022ewz}, while gravitational-wave detectors can also serve as ULDM probes~\cite{Vermeulen:2021epa}. Variations in nuclear charge radii can likewise leave signatures in long-baseline atom interferometers~\cite{Zhao:2024tvg}. Laser spectroscopy of nuclear line shapes has also been proposed as a means of detecting ULDM~\cite{Fuchs:2024xvc}. For axions and ALPs, spin-dependent couplings to nuclei enable searches with spin systems and (co)magnetometers~\cite{PhysRevLett.103.261801,Abel:2017rtm,Garcon:2019inh,Wu:2019exd,Jiang:2021dby,Bloch:2021vnn,Bloch:2022kjm,Lee:2022vvb,JEDI:2022hxa,Gao:2022nuq,Abel:2022vfg,Xu:2023vfn,Wei:2023rzs,Gavilan-Martin:2024nlo,PhysRevLett.133.191801}.

Recent studies have proposed probing ULDM-induced variations in nuclear energies through M\"ossbauer resonances using conventional spectroscopy~\cite{Gratta:2020hyp,Banerjee:2024bkp} and static schemes~\cite{Liu:2025kug,Zhang:2025rta,Gao:2023ggo}. The M\"ossbauer effect~\cite{Mossbauer} enables extraordinary energy resolution via recoil-free nuclear electromagnetic transitions. These proposals exploit the resonant absorption of emitted photons to achieve high energy resolution. At the recently developed High Energy Photon Source (HEPS)~\cite{10.1021/photonsci.6c00032}, the tiny spectral splitting can be directly resolved by the quantum beats of the coherent mixed state of different energies. Phase shifts in nuclear resonance have also attracted considerable interest~\cite{PhysRevLett.123.153902,2026NaPho..20..693L}. Nevertheless, a full quantum-mechanical treatment of ULDM-modulated coherent nuclear decay, and of the resulting phase signatures, remains to be developed. Thus, in this paper, we focus on scalar and axion-like ULDM, and treat the DM-nucleus-photon system as a frequency-modulated quantum system, with the energies of nuclear states periodically modulated by an oscillating classical DM field. We analytically solve the system with a time-varying Hamiltonian in analogy to the methods used in atomic and optical physics~\cite{Silveri_2017}. The theoretical analysis in this paper can provide a concrete basis and useful guidance for future M\"ossbauer spectroscopy experiments and other nuclear spectroscopy experiments involving ULDM.

The remainder of this paper is organized as follows: Sec.~\ref{sec:FMDM} presents a theoretical analysis of nuclear decay in an oscillating ULDM field. Sec.~\ref{sec:DMsignal} introduces two experimental setups based, respectively, on quantum beats in the time-dependent decay profile and on interference-fringe motion induced by phase modulation, and estimates their projected sensitivities. Sec.~\ref{sec:summary} summarizes the main findings.

\section{Frequency Modulation Induced by ULDM}
\label{sec:FMDM}
For bosonic ultralight DM, we model the local halo field as a coherently oscillating classical scalar field. Its angular frequency is $\omega_\phi=m_\phi+O(v^2)$, with a small dispersion arising from virial motion. Within a coherence time, the classical DM field can be written as
\begin{equation}
    \phi(t,\bx)=\frac{\sqrt{2\rho_{\rm DM}}}{m_\phi}\cos\left(\omega_\phi t-m_\phi\bv\cdot\bx+\theta\right),
\end{equation}
where $\rho_{\rm DM}\sim 0.4\,\text{GeV}/\text{cm}^3$ is the local halo DM density and $v\sim 10^{-3}$ is the virial velocity, which is negligible in this study. In the non-relativistic limit $\omega_\phi\approx m_\phi$, and the spatial variation is negligible within the nuclear scale; hence $\phi(t)\approx(\sqrt{\rho_{\rm DM}}/m_\phi)\cos (m_\phi t+\theta)$.

DM--nucleus couplings shift nuclear energy levels. For the electromagnetic (EM) transition between two nuclear states, $N_2\rightarrow N_1+\gamma$, the instantaneous energies are $E_2(t)=E_2+K_2\phi(t)$ and $E_1(t)=E_1+K_1\phi(t)$. We separate the Hamiltonian into an exactly solvable part and an interaction term, $\hat{H}=\hat{H}_0+\hat{H}_{\rm int}(t)$. The former part is
\begin{equation}
    \hat{H}_0=\left(\begin{matrix}
        E_1+K_1\phi(t) & 0 \\
        0 & E_2+K_2\phi(t)
    \end{matrix}
    \right).
\end{equation}
Solving the Schr\"odinger equation yields the corresponding Schr\"odinger-picture states:
\begin{align}
    |N_1,t\rangle=&\exp\left(-i E_1 t-iK_1\frac{\sqrt{2\rho_{\rm DM}}}{m_\phi^2}\sin (m_\phi t+\theta)\right)|N_1\rangle\nn\\
    |N_2,t\rangle=&\exp\left(-i E_2 t-iK_2\frac{\sqrt{2\rho_{\rm DM}}}{m_\phi^2}\sin (m_\phi t+\theta)\right)|N_2\rangle.
\end{align}
During each DM oscillation period $T_{\rm DM}\sim m_\phi^{-1}$, the states accumulate an additional phase $\delta\theta\sim\delta E T_{\rm DM}$, where $\delta E\sim K_{1,2}\sqrt{2\rho_{\rm DM}}/m_\phi$.

\subsection{Nuclear Transition Modulation and Time-Domain Profile}
The idea of DM-modulated nuclear transitions has been discussed in the literature. Refs.~\cite{Gratta:2020hyp,Banerjee:2024bkp,Liu:2025kug,Zhang:2025rta,Gao:2023ggo} modeled the process as conventional nuclear decay with time-dependent parameters. This treatment applies to slowly varying DM fields with masses well below the decay width and does not retain phase information. Ref.~\cite{Fuchs:2024xvc} described the DM-modulated nuclear quantum state and sideband structure by fourier expanding the additional phase and convoluting the nuclear lineshape with sidebands factor. Here we derive both the decay rate and the coherent photon state directly from quantum-mechanical principles.

In the Coulomb gauge, the interaction between nucleus and photon is described by
\begin{equation}
    \hat{H}_{\rm int}=-\int\dd^3 x\,\hat{\bJ}(\bx)\cdot\hat{\bA}(\bx),\label{eq:Hint}
\end{equation}
where $\hat{J}^i=e\bar{p}\gamma^i p$, and the photon field operator in the Schr\"odinger picture is
\begin{equation}
    \hat{\bA}(\bx)=\int\frac{V^{1/2}\dd^3 k}{(2\pi)^3(2\omega_\bk)^{1/2}}\left(\bm{\epsilon}_{\bk\lambda} a_\bk e^{i\bk\cdot\bx}e^{-i\omega_\bk t}+\bm{\epsilon}^*_{\bk\lambda} a_\bk^\dagger e^{-i\bk\cdot\bx}e^{i\omega_\bk t}\right).
\end{equation}
With this normalization, the photon states satisfy $\langle \bk\lambda|\bk\lambda\rangle=1$.

In nuclear electromagnetic decays, photons are emitted in electric (E) or magnetic (M) multipole modes with angular-momentum quantum numbers $LM$, denoted by $|\text{E}LM\rangle$ or $|\text{M}LM\rangle$. Therefore, the transition matrix element can be written as
\begin{equation}
    \langle N_1\omega|\hat{H}_{\rm int}|N_2\rangle=\sum_r O_r(\omega) e^{i\omega t},
\end{equation}
where $O_r$ denotes the nuclear multipole radiation operators and the sum over $r$ includes all relevant radiation modes. In matrix form, the interaction Hamiltonian is
\begin{equation}
    \hat{H}_{\rm int}=\left(\begin{matrix}
        0 & \sum_r O_r(\omega) e^{i\omega t}\\
        \sum_r O_r^\dagger(\omega) e^{-i\omega t} & 0
    \end{matrix}\right).
\end{equation}

\begin{figure}
    \centering
    \includegraphics[width=0.7\linewidth]{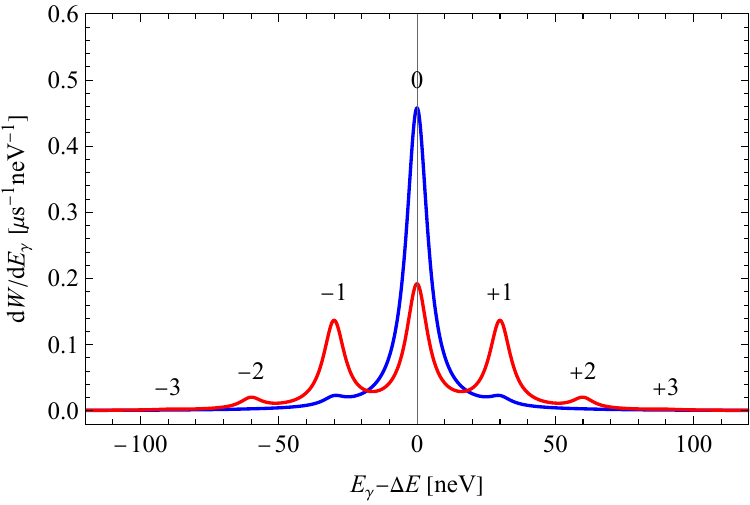}
    \caption{Spectrum of the DM-modulated $^{57}$Fe transition around the $\Delta E=14.4\,\text{keV}$ line as a function of the detuning $E_\gamma-\Delta E$. The photon radiation operators and the photon state density are assumed to be constant over the plotted range, and the decay width of the original spectral line is taken to be $\Gamma=4.67\,\text{neV}$. The DM mass is $m_\phi=30\,\text{neV}$. For the photon coupling in Eq.~\ref{eq:KphotonCoup}, the red curve corresponds to $f_\gamma=1.25\times 10^8\,\text{GeV}$, and the blue curve corresponds to $f_\gamma=5\times 10^8\,\text{GeV}$. Sideband indices are labeled above the peaks.}
    \label{fig:DecayRate}
\end{figure}

If the lifetime of the excited state is large compared to the timescale of consideration, then the decay can be treated perturbatively. At early times, the interaction-picture coefficient of the initial state satisfies $c_i(t)\approx 1$. The final-state coefficient is then
\begin{equation}
    c_f(t)=-i\int_0^t\dd t'\langle f|\hat{H}_I(t')|i\rangle,\label{eq:cf}
\end{equation}
where
\begin{align}
    \langle f|\hat{H}_I(t')|i\rangle=&\langle f|e^{iH_0 t'}\hat{H}_{\rm int}(t')e^{-iH_0 t'}|i\rangle\nn\\
    =&\sum_r O_r(\omega)e^{i\omega t'}\exp\left(-i(E_2-E_1)t'-i(K_2-K_1)\frac{\sqrt{2\rho_{\rm DM}}}{m_\phi^2}\sin(m_\phi t'+\theta)\right)\nn\\
    =&\sum_r O_r(\omega)\exp\left(-i(\Delta E-\omega)t'-iK\frac{\sqrt{2\rho_{\rm DM}}}{m_\phi^2}\sin(m_\phi t'+\theta)\right).
\end{align}
Here we define $K=K_2-K_1$, $\Delta E=E_2-E_1$. The sinusoidally modulated phase factor can be expanded in Bessel functions:
\begin{equation}
    \exp\left(-iK\frac{\sqrt{2\rho_{\rm DM}}}{m_\phi^2}\sin(m_\phi t'+\theta)\right)=\sum_{n=-\infty}^\infty J_n\left(K\frac{\sqrt{2\rho_{\rm DM}}}{m_\phi^2}\right)e^{-in(m_\phi t'+\theta)}.
\end{equation}
Therefore,
\begin{align}
    c_f(t)=&-i\sum_r O_r(\omega)\int_0^t\dd t'\exp\left(-i(\Delta E-\omega)t'-iK\frac{\sqrt{2\rho_{\rm DM}}}{m_\phi^2}\sin(m_\phi t'+\theta)\right)\nonumber\\
    =&-i\sum_r O_r(\omega)\int_0^t\dd t'\sum_{n=-\infty}^\infty\exp\left(-i(\Delta E-\omega+n m_\phi)t'\right)e^{-in\theta}J_n\left(K\frac{\sqrt{2\rho_{\rm DM}}}{m_\phi^2}\right)\nonumber\\
    =&\sum_r O_r(\omega)\sum_{n=-\infty}^\infty\frac{e^{-i(\Delta E+n m_\phi-\omega)t}-1}{\Delta E+n m_\phi-\omega}e^{-in\theta}J_n\left(K\frac{\sqrt{2\rho_{\rm DM}}}{m_\phi^2}\right).
\end{align}
For sufficiently large $t$,
\begin{equation}
    \frac{e^{-i\Omega t}-1}{\Omega}=\frac{e^{-i\frac{\Omega}{2} t}-e^{i\frac{\Omega}{2} t}}{\Omega}e^{-i\frac{\Omega}{2} t}=-i\frac{2\sin\left(\frac{\Omega}{2}t\right)}{\Omega}e^{-i\frac{\Omega}{2} t}\rightarrow-2\pi i\delta\left(\Omega\right)e^{-i\frac{\Omega}{2}t}.
\end{equation}
The interaction-picture final state is therefore
\begin{equation}
    |f\rangle=-it\sum_{n=-\infty}^\infty\left(\sum_r O_r(\Delta E+nm_\phi)e^{-in\theta}J_n\left(K\frac{\sqrt{2\rho_{\rm DM}}}{m_\phi^2}\right)|\gamma(\Delta E+nm_\phi)\rangle\right)\otimes|N_2\rangle.
\end{equation}
Omitting overall factors, the Schr\"odinger-picture state of the emitted photon within the photon coherence time is
\begin{equation}
    |\gamma\rangle\propto\sum_{n=-\infty}^\infty\left(\sum_r O_r(\Delta E+nm_\phi)\right)J_n\left(K\frac{\sqrt{2\rho_{\rm DM}}}{m_\phi^2}\right)e^{-i(\Delta E+nm_\phi)t-in\theta}|\gamma(\Delta E+nm_\phi)\rangle.
\end{equation}
Modulation of the nuclear energies gives rise to an infinite series of sidebands at $\omega=\Delta E+nm_\phi$, with $n$ an integer, corresponding to the absorption and emission of DM quanta accompanying photon emission. The energy-differential decay rate is
\begin{equation}
    W(\omega)=\lim_{t\rightarrow\infty}\frac{|c_f(t)|^2}{t}=\left|\sum_r O_r(\omega)\right|^2\sum_{n=-\infty}^\infty J_n^2\left(K\frac{\sqrt{2\rho_{\rm DM}}}{m_\phi^2}\right)2\pi\delta(\Delta+nm_\phi-\omega).
\end{equation}
The decay rate of each sideband is
\begin{equation}
    W_n=2\pi\left|\sum_r O_r(\Delta E+nm_\phi)\right|^2J_n^2\left(K\frac{\sqrt{2\rho_{\rm DM}}}{m_\phi^2}\right)\rho(\Delta E+nm_\phi),
\end{equation}
where
\[\rho(\omega)=\frac{\omega^2 V}{2\pi^2}\]
is the photon state density. Ref.~\cite{Fuchs:2024xvc} pointed out that the decay rate exhibits beating if the parameters in the formula for the decay rate are oscillating along with the DM field; here we provide a full derivation using a time-dependent Hamiltonian, which also reveals the phase information. If the local density of DM is small and the interaction between DM and nuclei is weak, $|K|\sqrt{2\rho_{\rm DM}}/m_\phi^2\ll 1$. Apart from the original spectral line $n=0$, only the first sidebands $n=\pm 1$ are important. In this regime,
\[J_{\pm 1}\left(K\frac{\sqrt{2\rho_{\rm DM}}}{m_\phi^2}\right)\approx\pm \frac{1}{2}K\frac{\sqrt{2\rho_{\rm DM}}}{m_\phi^2},\]
and
\begin{align}
    W_{+1}=&2\pi\left|\sum_r O_r(\Delta E+m_\phi)\right|^2 K^2\frac{\rho_{\rm DM}}{2m_\phi^4}\rho(\Delta E+m_\phi)\nn\\
    W_{-1}=&2\pi\left|\sum_r O_r(\Delta E-m_\phi)\right|^2 K^2\frac{\rho_{\rm DM}}{2m_\phi^4}\rho(\Delta E-m_\phi).
\end{align}
To illustrate the resulting spectral structure, Fig.~\ref{fig:DecayRate} shows the differential decay rate $\dd W/\dd E_\gamma$, including natural broadening.

Precision time-domain nuclear-decay spectroscopy relies on interference among decay amplitudes. If the photon radiation operators are independent of photon energy,
\begin{equation}
    |\gamma\rangle\propto\sum_{n=-\infty}^\infty J_n\left(K\frac{\sqrt{2\rho_{\rm DM}}}{m_\phi^2}\right)e^{-i(\Delta E+nm_\phi)t-in\theta}|\gamma(\Delta E+nm_\phi)\rangle.
\end{equation}
A photon detector measures the magnitude of the photon wave function at the detector positions $\bx_{\rm det}$. For this theoretical estimate, we assume the detection efficiency to be 100\%. The probability of detecting a decay photon at time $t$ by a detector at positions $\bx_{\rm det}$ is
\begin{equation}
    P(t)=\sum_{\bx_{\rm det}}|\langle \bx_{\rm det}|f\rangle(t)|^2=\Gamma e^{-\Gamma t}\left|\sum_{n=-\infty}^\infty J_n\left(K\frac{\sqrt{2\rho_{\rm DM}}}{m_\phi^2}\right)e^{-i(\Delta E+nm_\phi)t-in\theta}\right|^2=\Gamma e^{-\Gamma t},\label{eq:cancel}
\end{equation}
where $\Gamma$ is the decay width of the original spectral line. Energy modulation therefore produces a frequency-modulated (FM) photon while leaving the total decay profile unchanged. Interference appears only in phase oscillations, not in the photon-count profile.

More generally, if the photon radiation operators are independent of photon energy, arbitrary modulation of the nuclear energy produces an FM photon without changing the photon-count profile. To demonstrate this, consider a slowly varying DM field $\phi(t)$, for which the corresponding states are
\begin{align}
    |N_1,t\rangle=&\exp\left(-i E_1 t-iK_1\int_0^t\dd\tau\,\phi(\tau)\right)|N_1\rangle\nn\\
    |N_2,t\rangle=&\exp\left(-i E_2 t-iK_2\int_0^t\dd\tau\,\phi(\tau)\right)|N_2\rangle.
\end{align}
Therefore,
\begin{equation}
    \langle f|\hat{H}_i(t')|i\rangle=\sum_r O_r(\omega)\exp\left(-i(\Delta E-\omega)t'-iK\int_0^{t'}\dd\tau\,\phi(\tau)\right).
\end{equation}
The additional phase factor can be decomposed into Fourier components,
\begin{equation}
    \exp\left(-iK\int_0^{t'}\dd\tau\,\phi(\tau)\right)=\int\dd\Omega\,\tilde{F}(\Omega)e^{-i\Omega t'}.
\end{equation}
Consequently,
\begin{align}
    c_f(t)=&-i\int_0^t\dd t'\,\sum_r O_r(\omega)\exp\left(-i(\Delta E-\omega)t'-iK\int_0^{t'}\dd\tau\,\phi(\tau)\right)\nonumber\\
    =&-i\int\dd\Omega\int_0^t\dd t'\,\sum_r O_r(\omega)\exp\left(-i(\Delta E-\omega+\Omega)t'\right)\tilde{F}(\Omega)\nonumber\\
    =&\sum_r O_r(\omega)\int\dd\Omega\,\tilde{F}(\Omega)\frac{e^{-i(\Delta E+\Omega-\omega)t}-1}{\Delta E+\Omega-\omega}.
\end{align}
In the large-$t$ limit,
\begin{align}
    c_f(t)\rightarrow&\sum_r O_r(\omega)\int\dd\Omega\,\tilde{F}(\Omega)(-2\pi it)\delta(\Delta E+\Omega-\omega)\nonumber\\
    =&-2\pi it\sum_r O_r(\omega)\tilde{F}(\omega-\Delta E).
\end{align}
The emitted photon state is then
\begin{equation}
    |\gamma\rangle\propto\int\dd\omega\,\tilde{F}(\omega-\Delta E)|\gamma(\omega-\Delta E)\rangle.
\end{equation}
Finally, the probability of detecting a photon at time $t$ is
\begin{align}
    P(t)=\sum_{\bx_{\rm det}}|\langle\bx_{\rm det}|f\rangle(t)|^2=&\Gamma e^{-\Gamma t}\left|\int\dd\omega\,\tilde{F}(\omega-\Delta E)e^{i\omega t}\right|^2\nonumber\\
    =&\Gamma e^{-\Gamma t}\left|\int\dd\omega\,\tilde{F}(\omega-\Delta E)e^{i(\omega-\Delta E)t}e^{i\Delta Et}\right|^2\nonumber\\
    =&\Gamma e^{-\Gamma t}\left|\int\dd\omega\,\tilde{F}(\omega-\Delta E)e^{i(\omega-\Delta E)t}\right|^2\nonumber\\
    =&\Gamma e^{-\Gamma t}\left|\exp\left(-iK\int_0^t\dd\tau\,\phi(\tau)\right)\right|^2\nonumber\\
    =&\Gamma e^{-\Gamma t}.
\end{align}
Consequently, regardless of how the nuclear energy is modulated, the decay profile remains unchanged and no quantum beats arise\footnote{In comparison, DM directional coupling to the nuclear dipole moment may genuinely split each state and lead to beating, yet the splitting energy relies the coupling strength and is different from the DM particle mass.}.

In contrast, if the photon radiation operators depend strongly on the photon energy~\cite{Dai:2025von,Guo:2026lzo}, or if the emitted photons pass through an energy-selective filter, the cancellation in Eq.~\ref{eq:cancel} is incomplete and the time-domain photon-count profile exhibits beats.

\subsection{Modulated EM Transition Elements}
We next allow the electromagnetic radiation operators themselves to be modulated by the oscillating DM field. For a DM--photon coupling described by the Lagrangian
\[\mathcal{L}\supset-\frac{\phi}{4f_\gamma}F^2,\]
the DM field shifts the electromagnetic fine-structure constant according to
\[\alpha\rightarrow\alpha-\frac{\alpha\phi}{f_\gamma}=\alpha\left(1-\frac{\phi}{f_\gamma}\right).\]
The interaction Hamiltonian $\hat{H}_{\rm int}$ in Eq.~\ref{eq:Hint} is proportional to the elementary charge $e$, and hence $O_r\propto\alpha^{1/2}$. It follows that
\[\sum_r O_r(\omega)\rightarrow\sum_r O_r(\omega)\left(1-\frac{1}{f_\gamma}\frac{\sqrt{2\rho_{\rm DM}}}{m_\phi}\cos(m_\phi t+\theta)\right)^{1/2}.\]
When both $|K|\sqrt{2\rho_{\rm DM}}/m_\phi^2$ and $(1/f_\gamma)\sqrt{2\rho_{\rm DM}}/m_\phi^2$ are small,
\begin{align}
    c_f(t)=&-i\sum_r O_r(\omega)\int_0^t\dd t'\exp\left(-i(E_2-E_1-\omega)t'-iK\frac{\sqrt{2\rho_{\rm DM}}}{m_\phi^2}\sin(m_\phi t'+\theta)\right)\nn\\
    &\left(1-\frac{1}{f_\gamma}\frac{\sqrt{2\rho_{\rm DM}}}{m_\phi}\cos(m_\phi t+\theta)\right)^{1/2}\nn\\
    \approx&-i\sum_r O_r(\omega)\int_0^t\dd t'e^{-i(\Delta E-\omega)t'}\nn\\
    &\left(1-iK\frac{\sqrt{2\rho_{\rm DM}}}{m_\phi^2}\sin(m_\phi t'+\theta)-\frac{1}{2f_\gamma}\frac{\sqrt{2\rho_{\rm DM}}}{m_\phi}\cos(m_\phi t'+\theta)\right)\nn\\
    =&\sum_r O_r(\omega)\left[\frac{e^{-i(\Delta E-\omega)t}-1}{\Delta E-\omega}+\left(K-\frac{m_\phi}{2f_\gamma}\right)\frac{\sqrt{2\rho_{\rm DM}}}{2m_\phi^2}\frac{e^{-i(\Delta E-\omega+m_\phi)t}}{\Delta E-\omega+m_\phi}e^{-i\theta}\right.\nn\\
    &\left.-\left(K+\frac{m_\phi}{2f_\gamma}\right)\frac{\sqrt{2\rho_{\rm DM}}}{2m_\phi^2}\frac{e^{-i(\Delta E-\omega-m_\phi)t}}{\Delta E-\omega-m_\phi}e^{i\theta}\right].\label{eq:cf_photon_coup}
\end{align}
Interference between nuclear-energy modulation and transition-amplitude modulation produces asymmetric sidebands:
\begin{align}
    W_{+1}=&2\pi\left|\sum_r O_r(\Delta E+m_\phi)\right|^2 \left(K-\frac{m_\phi}{2f_\gamma}\right)^2\frac{\rho_{\rm DM}}{2m_\phi^4}\rho(\Delta E+m_\phi)\nn\\
    W_{-1}=&2\pi\left|\sum_r O_r(\Delta E-m_\phi)\right|^2 \left(K+\frac{m_\phi}{2f_\gamma}\right)^2\frac{\rho_{\rm DM}}{2m_\phi^4}\rho(\Delta E-m_\phi).
\end{align}
For $K=\pm m_\phi/2f_\gamma$, one of the first sidebands vanishes. If DM couples only to photons, the induced DM--nucleus coupling can be estimated as~\cite{Gratta:2020hyp,Banerjee:2024bkp,Zhang:2025rta}:
\begin{equation}
    K\approx-\frac{Z\alpha}{A^{1/3}r_0 f_\gamma},\label{eq:KphotonCoup}
\end{equation}
where $Z$ is the atomic number, $A$ is the atomic mass number, and $r_0\approx 1.2\,\text{fm}$ is the nucleon radius. This leads to
\begin{equation}
    \frac{Z\alpha}{A^{1/3} r_0}\approx\frac{m_\phi}{2}.\label{eq:nuclearEMenergy}
\end{equation}
The left-hand side of Eq.~\ref{eq:nuclearEMenergy} is roughly the energy of nuclear electromagnetic emission, typically ranging from keV to MeV. Consequently, appreciable cancellation occurs only for DM masses in the keV--MeV range and is therefore irrelevant to ULDM.

However, modulation of the interaction strength means that the emitted photon is no longer purely frequency modulated, and its time-domain decay profile exhibits beats even when the nuclear radiation operators are independent of photon energy. Returning to Eq.~\ref{eq:cf_photon_coup} and Fourier expanding the additional phase factor gives
\begin{equation}
    \exp\left(-iK\frac{\sqrt{2\rho_{\rm DM}}}{m_\phi^2}\sin(m_\phi t'+\theta)\right)\left(1-\frac{1}{f_\gamma}\frac{\sqrt{2\rho_{\rm DM}}}{m_\phi}\right)^{1/2}=\sum_{n=-\infty}^\infty \tilde{F}_n e^{-in m_\phi t'}.
\end{equation}
Therefore,
\begin{equation}
    c_f(t)=\sum_r O_r(\omega)\sum_{n=-\infty}^\infty\frac{e^{-i(\Delta E-\omega+nm_\phi)t}-1}{\Delta E-\omega+nm_\phi}\tilde{F}_n.
\end{equation}
The interaction-picture final state is
\begin{equation}
    |f\rangle=-it\sum_{n=-\infty}^\infty\left(\sum_r O_r(\Delta E+nm_\phi)\tilde{F}_n|\gamma(\Delta E+nm_\phi)\rangle\right)\otimes|N_2\rangle.
\end{equation}
If the photon radiation operators are independent of photon energy, the Schr\"odinger-picture state of the emitted photon becomes
\begin{equation}
    |\gamma\rangle\propto\sum_{n=-\infty}^\infty \tilde{F}_n e^{-i(\Delta E+nm_\phi)t}|\gamma(\Delta E+nm_\phi)\rangle.
\end{equation}
The probability of detecting an emitted photon at time $t$ is
\begin{equation}
    P(t)=\sum_{\bx_{\rm det}}|\langle \bx_{\rm det}|f \rangle(t)|^2=\Gamma e^{-\Gamma t}\left|\sum_{n=-\infty}^\infty\tilde{F}_n e^{-i(\Delta E+nm_\phi)t}\right|^2=\Gamma e^{-\Gamma t}\left|1-\frac{1}{f_\gamma}\frac{\sqrt{2\rho_{\rm DM}}}{m_\phi}\cos(m_\phi t+\theta)\right|.
\end{equation}
In this case, beating originates from modulation of the electromagnetic coupling between the nuclear charge and current distributions and the photon field, rather than from variations in nuclear binding energy. Its magnitude is suppressed by the ratio of the nuclear electromagnetic emission energy to $m_\phi$.

\section{Dark Matter Signal}
\label{sec:DMsignal}
In this section, we examine possible experimental signals induced by the DM modulation of nuclear decay. In Refs.~\cite{Dai:2025von,Guo:2026lzo}, it has been shown that energy-dependent photon radiation operators in nuclear transitions result in quantum beats in the time domain. Conversely, when photon radiation operators are independent of photon energy, DM leaves the total decay rate unchanged and modulates only the photon phase. These two regimes motivate distinct experimental strategies.

\subsection{Quantum Beats}
A time-dependent decay rate requires photon-energy-dependent radiation operators. The amplitude of quantum beats is therefore suppressed by the derivatives of these operators. For the $^{57}$Fe 14.4 keV spectral line, the transition is dominantly magnetic dipole with $<10^{-4}$ electric-quadrupole mixing. The transition operator therefore scales as $O(\omega)\propto\omega^{3/2}$. Expanding around $\Delta E$ gives
\begin{equation}
    O(\omega)\approx O(\Delta E)\left[1+\frac{3}{2\Delta E}(\omega-\Delta E)+\frac{3}{8(\Delta E)^2}(\omega-\Delta E)^2\right].
\end{equation}
Assuming that $K\sqrt{2\rho_{\rm DM}}/m_\phi\Delta E\ll 1$, the coherent photon state is
\begin{equation}
    |\gamma\rangle\propto\, O(\Delta E)\sum_{n=-\infty}^{\infty}\left(1+n\frac{3m_\phi}{2\Delta E}\right)^{3/2}J_n\left(K\frac{\sqrt{2\rho_{\rm DM}}}{m_\phi^2}\right)e^{-i(\Delta E+nm_\phi)t-in\theta}|\gamma(\Delta E-m_\phi)\rangle.
\end{equation}
Substituting this expression into Eq.~\ref{eq:cancel} yields the photon-detection probability:
\begin{equation}
    P(t)=\Gamma e^{-\Gamma t}\left[1+3\frac{m_\phi}{\Delta E}K\frac{\sqrt{2\rho_{\rm DM}}}{m_\phi^2}\cos(m_\phi t+\theta)\right],\label{eq:DMbeats}
\end{equation}
where $m_\phi/\Delta E\sim 10^{-12}$.

\begin{figure}
    \centering
    \includegraphics[width=0.5\linewidth]{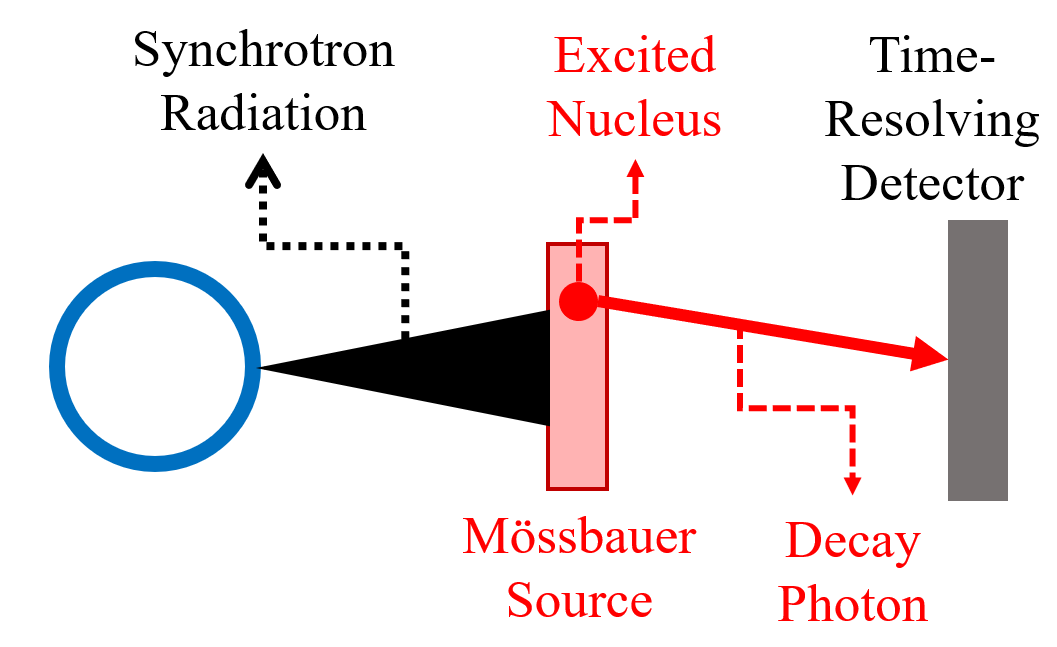}
    \caption{Schematic design of the proposed ULDM search using quantum beats in the decay profile of synchrotron-radiation-excited $^{57}$Fe M\"ossbauer nuclei.}
    \label{fig:illu2}
\end{figure}

The resulting ULDM-induced quantum beats could be measured at synchrotron facilities such as HEPS~\cite{10.1021/photonsci.6c00032} using photon detectors with nanosecond timing resolution. Fig.~\ref{fig:illu2} illustrates the proposed setup. Broadband synchrotron radiation is incident on an $^{57}$Fe M\"ossbauer source. During each synchrotron period $T_{\rm syn}$, a small fraction of the M\"ossbauer nuclei is excited and subsequently undergoes DM-modulated coherent decay. Decay photons are recorded by a nanosecond-resolution detector, and their arrival times are sorted into $\sim 1\,\text{ns}$ bins to construct the time-dependent decay profile. Templates corresponding to different DM masses are then fitted to the measured profile, yielding a $p$-value used to test for a DM signal.

\begin{figure}
    \centering
    \includegraphics[width=0.6\linewidth]{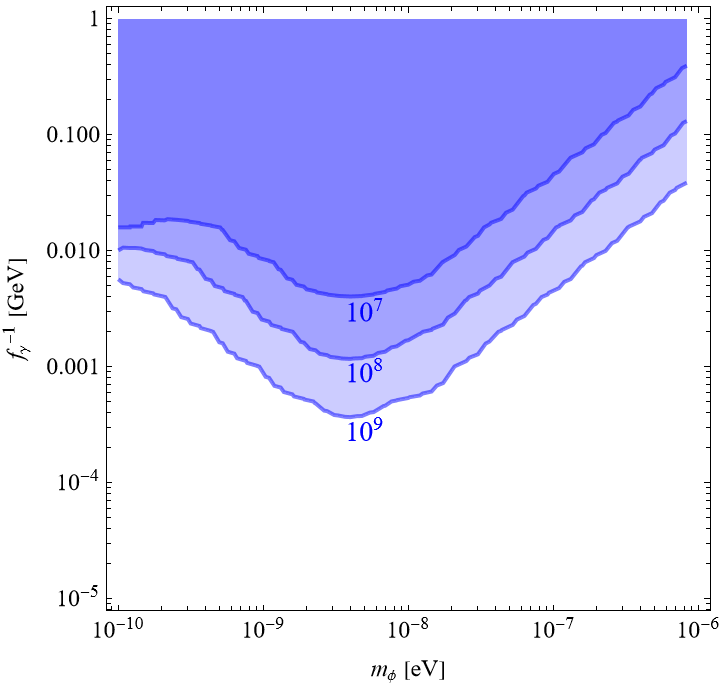}
    \caption{Projected exclusion region of the proposed experiment using beating in the time-domain decay profile at HEPS for ULDM coupled to photons. Decay photons are recorded for $160\,\text{ns}$ after each synchrotron-radiation excitation. Labels denote the total number of excited M\"ossbauer nuclei, $N_{\rm syn}$.}
    \label{fig:BeatPlotPhoton}
\end{figure}

We estimate the sensitivity using a simplified procedure. We neglect electron scattering, assume $T_{\rm syn}=160\,\text{ns}$, and divide the time domain into $1\,\text{ns}$ bins indexed by $i$. For each bin, the expected photon counts are calculated using the DM prediction in Eq.~\ref{eq:DMbeats} and the null hypothesis $P(t)=\Gamma e^{-\Gamma t}$. We compare the resulting $P_{\text{DM},i}$ and $P_{0,i}$ to determine the sensitivity. Assuming Poisson-distributed counts in each bin, we use the chi-squared statistic and classify a DM parameter point as lying within the projected sensitivity region when
\begin{equation}
    \chi^2=\sum_i\frac{(N_{\rm syn} P_{\text{DM},i}-N_{\rm syn} P_{0,i})^2}{N_{\rm syn} P_{0,i}}\gtrsim\chi^2_{0.95}(160),
\end{equation}
Here $N_{\rm syn}$ denotes the total number of excited M\"ossbauer nuclei over the full experiment and is determined by the measurement duration. For DM coupled to photons through
\[\mathcal{L}\supset-\frac{\phi}{4f_\gamma}F^2,\]
Fig.~\ref{fig:BeatPlotPhoton} shows the results. The projected sensitivity is substantially weakened by the weak energy dependence of the photon radiation operators and the small DM mass. However, an energy-dependent filter applied to the decay photons could lift the precise cancellation among Fourier components and potentially generate a much larger beat signal without the $m_\phi/\Delta E$ suppression.

\subsection{Resolving Phase Modulation}
As shown in Sec.~\ref{sec:FMDM}, if nuclear transition photon radiation operators $O_r$ are independent of photon energy, or their energy dependence is too weak, quantum beats are unobservable. The total decay rate then remains the same as in the absence of DM, even for a coherent photon state, and DM modulation appears solely as an oscillating phase $\Delta\varphi\propto\sin(m_\phi t+\theta)$:
\begin{equation}
    |\gamma\rangle\propto\exp\left(-i\omega t-iK\frac{\sqrt{2\rho_{\rm DM}}}{m_\phi^2}\sin(m_\phi t+\theta)\right).
\end{equation}

\begin{figure}
    \centering
    \includegraphics[width=0.95\linewidth]{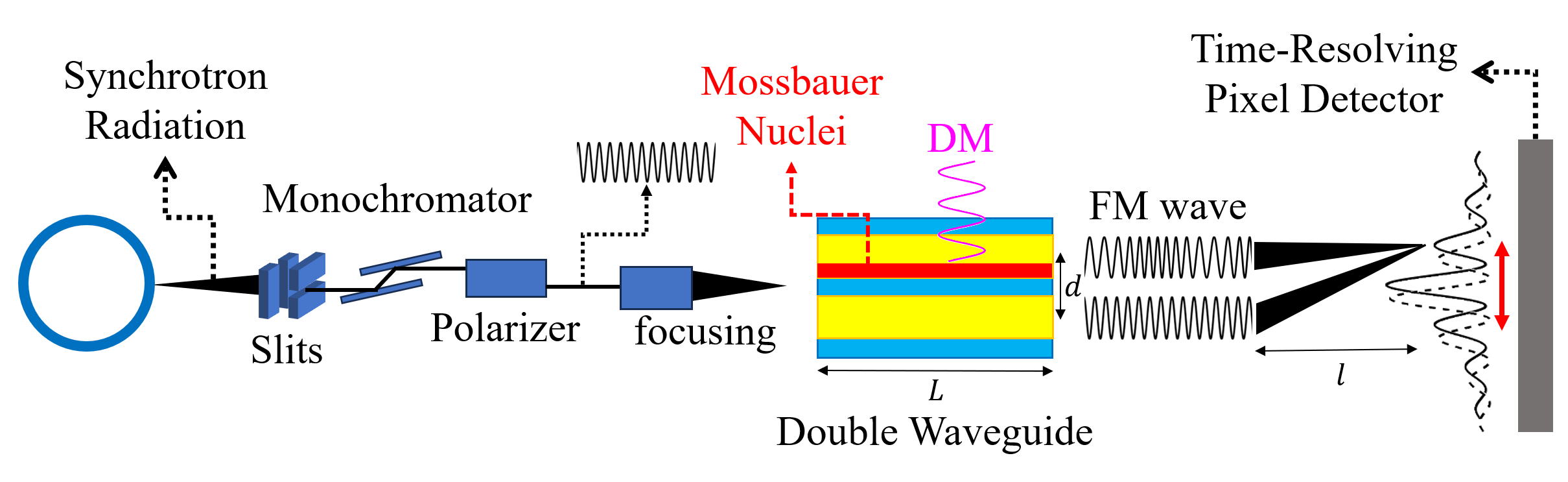}
    \caption{Schematic design of the phase-resolving ULDM detection experiment.}
    \label{fig:illu}
\end{figure}

Recent advances have made phase-resolving nuclear X-ray measurements possible~\cite{PhysRevLett.123.153902,2026NaPho..20..693L}. Consequently, inspired by the experimental setup in Ref.~\cite{2026NaPho..20..693L}, we propose a schematic design of a ULDM detection experiment illustrated in Fig.~\ref{fig:illu}. The experiment uses a high-intensity beam from a synchrotron facility such as HEPS. A series of monochromators, similar to that in Fig.~2 of Ref.~\cite{2026NaPho..20..693L}, converts the broadband radiation into a highly monochromatic beam with a relatively narrow bandwidth. The difference is that in our experiment, the monochromator has to be non-nuclear so that it is not affected by the ULDM field. This beam is then focused and front-coupled into a double waveguide. One waveguide channel contains resonant nuclei that can coherently absorb X-ray photons and subsequently emit decay photons, thereby introducing phase shifts. In the presence of an oscillating DM field, the emitted photons acquire an oscillating phase. The two output waves interfere, producing a pattern on a time-resolving pixel detector at a distance away from the waveguide exit. Because the phase difference varies with time, the interference fringes shift periodically. Resolving these shifts would provide sensitivity to both the amplitude and frequency of the oscillating DM field.

The sensitivity of this proposed experiment is estimated by a simple method. Assume that every photon traversing the resonant channel is affected by the M\"ossbauer nuclei and acquires a phase shift, corresponding to ideal interference contrast. The photon wave function at exit angle $\xi$ is then proportional to
\begin{equation}
    \exp\left[-i\omega(t-t_1)-i\beta\sin(m_\phi(t-t_1))-i\varphi\right]+\exp\left[-i\omega(t-t_2)\right],
\end{equation}
where $\beta=K\sqrt{2\rho_{\rm DM}}/m_\phi^2$, and $\varphi$ is the common phase shift due to photon--nucleus interactions regardless of the DM field. The propagation times along the two optical paths are
\begin{align}
    t_1=&n L+l-\frac{d}{2}\sin\xi,\nn\\
    t_2=&n L+l+\frac{d}{2}\sin\xi,
\end{align}
where $L$ is the length of the waveguide, $n$ is the diffraction parameter of the waveguide, $l$ is the distance from the waveguide to the photon detector, and $d$ is the separation between the two channels of the waveguide. Consequently, the photon-count rate is proportional to
\begin{align}
    &\left|\exp\left[-i(\omega t_2-\omega t_1+\varphi)-i\beta\sin(m_\phi (t-t_1))\right]+1\right|^2\nn\\
    =&2\left\{1+\cos\left[\omega(t_2-t_1)+\varphi+\beta\sin(m_\phi(t-t_1))\right]\right\}.
\end{align}
Interference maxima satisfy
\begin{equation}
    \omega d\sin\xi+\varphi+\beta\sin\left[m_\phi\left(t-n L-l+\frac{d}{2}\sin\xi\right)\right]=2\pi k,
\end{equation}
where $k\in\mathbb{Z}$. This equation can be rewritten as
\begin{align}
    &\omega d\sin\xi+\beta\sin\left[m_\phi\left(t-n L-l\right)\right]\cos\!\left(\!m_\phi\frac{d}{2}\sin\xi\!\right)+\beta\cos\left[m_\phi\left(t-n L-l\right)\right]\sin\!\left(\!m_\phi\frac{d}{2}\sin\xi\!\right)\nn\\
    =&2\pi k-\varphi.
\end{align}
For the fringes near the center of the detector, $m_\phi d\sin\xi\ll 1$. Since $\beta\ll 1\lesssim\omega d$, the condition simplifies to
\begin{equation}
    \omega d\sin\xi+\beta\sin\left[m_\phi\left(t-n L-l\right)\right]=2\pi k-\varphi.
\end{equation}

It follows that
\begin{equation}
    \sin\xi=\frac{2\pi k-\varphi}{\omega d}-\frac{\beta}{\omega d}\sin\left[m_\phi\left(t-n L-l\right)\right].
\end{equation}
The maximal fringe displacement is
\begin{equation}
    \Delta\xi=\frac{2|K|\sqrt{2\rho_{\rm DM}}}{\omega d m_\phi^2},
\end{equation}
where $\omega=\Delta E$.

Ref.~\cite{2026NaPho..20..693L} gave an estimate of the phase shift resolution, $0.13\,\text{rad}$ for $N_\gamma=300$ photons in an interference pattern, and the resolution of the phase shift is statistically proportional to $1/\sqrt{N_\gamma}$. For our sensitivity estimate, we therefore require
\begin{equation}
    \Delta\varphi=\frac{2|K|\sqrt{2\rho_{\rm DM}}}{m_\phi^2}\sim 0.13\,\text{rad}\times \left(\frac{N_\gamma}{300}\right)^{-1/2}.
\end{equation}
Assume that the DM field remains coherent for $10^6$ oscillation periods. At least four time frames per period are required to resolve the maximum displacement, and photons from different periods can be combined. If the synchrotron supplies one photon per $T_{\rm syn}$, then $N_\gamma\sim 1/4\times10^6\times 2\pi/m_\phi T_{\rm syn}$. Taking the $14.4\,\text{keV}$ line of $^{57}$Fe as an example, we consider DM couplings to photons, gluons, and quarks described by (see Appendix~\ref{app:DM-N} for details)
\[\mathcal{L}\supset-\frac{\phi}{4f_\gamma}F^2-\frac{\phi}{4f_g}G^2-\frac{\phi}{f_{\hat{m}}}\hat{m}(\bar{u}u+\bar{d}d),\]
where $\hat{m}\sim 3.5\,\text{MeV}$ is the average mass of the light quarks $u$ and $d$. The corresponding nuclear energy shifts are characterized by
\begin{align}
    \text{photon coupling: }\quad K=&-\frac{Z\alpha}{A^{1/3}r_0 f_\gamma},\nonumber\\
    \text{gluon coupling: }\quad K=&-\frac{8.4\,\text{MeV}}{f_g},\nonumber\\
    \text{quark coupling: }\quad K=&\frac{12.3\,\text{MeV}}{f_{\hat{m}}},
\end{align}
where $r_0\approx 1.2\,\text{fm}$ is the typical nucleon scale. These assumptions yield the sensitivity estimates
\begin{align}
    f_\gamma^{-1}\sim &7.0\times 10^{-30}\,\text{GeV}^{-1}\left(\frac{m_\phi}{10^{-14}\,\text{eV}}\right)^{5/2}\left(\frac{T_{\rm syn}}{160\,\text{ns}}\right)^{1/2},\nonumber\\
    f_g^{-1}\sim &6.7\times 10^{-30}\,\text{GeV}^{-1}\left(\frac{m_\phi}{10^{-14}\,\text{eV}}\right)^{5/2}\left(\frac{T_{\rm syn}}{160\,\text{ns}}\right)^{1/2},\nonumber\\
    f_{\hat{m}}^{-1}\sim &4.6\times 10^{-30}\,\text{GeV}^{-1}\left(\frac{m_\phi}{10^{-14}\,\text{eV}}\right)^{5/2}\left(\frac{T_{\rm syn}}{160\,\text{ns}}\right)^{1/2}.\label{eq:sens}
\end{align}

\begin{figure}
    \centering
    \begin{subfigure}{0.495\linewidth}
        \centering
        \includegraphics[width=\linewidth]{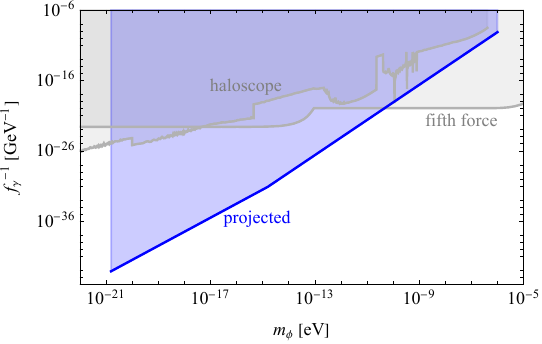}
        \caption{Scalar DM-Photon Coupling}
        \label{fig:PhotonLimitsProj}
    \end{subfigure}
    \begin{subfigure}{0.495\linewidth}
        \centering
        \includegraphics[width=\linewidth]{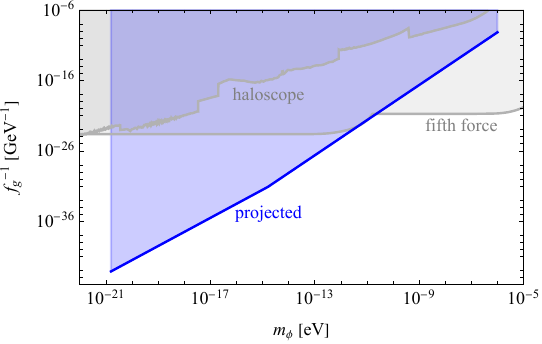}
        \caption{Scalar DM-Gluon Coupling}
        \label{fig:GluonLimitsProj}
    \end{subfigure}
    \begin{subfigure}{0.495\linewidth}
        \centering
        \includegraphics[width=\linewidth]{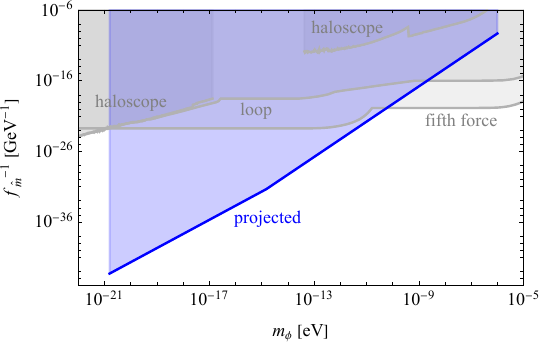}
        \caption{Scalar DM-Quark Coupling}
        \label{fig:SymQuarkLimitsProj}
    \end{subfigure}
    \begin{subfigure}{0.495\linewidth}
        \centering
        \includegraphics[width=\linewidth]{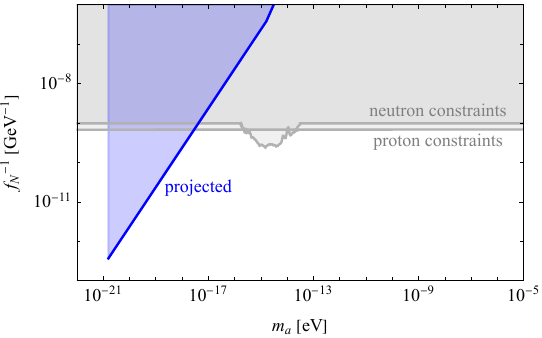}
        \caption{ALP-Nucleon Coupling}
        \label{fig:AxionLimitsProj}
    \end{subfigure}
    \caption{Projected exclusion regions for a phase-resolving ${\rm ^{57}Fe}$ HEPS experiment with scalar ULDM coupled to photons, gluons, and quarks, and with ALPs derivatively coupled to nucleons. The measurement duration is set to be $T_{\rm exp}=30\,\text{day}$, and $T_{\rm syn}=160\,\text{ns}$. In the scalar ULDM plots, the shaded regions represent combined existing constraints from haloscopes~\cite{VanTilburg:2015oza,Hees:2016gop,Antypas:2019qji,Savalle:2020vgz,Kennedy:2020bac,Aharony:2019iad,Campbell:2021mnu,Vermeulen:2021epa,Oswald:2021vtc,Zhang:2022ewz,Sherrill:2023zah,Banerjee:2023bjc} and fifth-force/equivalence-principle measurements~\cite{Smith:1999cr,Wagner:2012ui,Hees:2018fpg,Leefer:2016xfu,Berge:2017ovy}. The scalar DM-quark coupling plot also includes constraints from loop-diagram-induced DM-photon coupling~\cite{Flambaum:2024zyt}. In the ALP plot (lower right), the shaded regions represent combined existing constraints on ALP-neutron and ALP-proton couplings~\cite{Adelberger:2006dh,PhysRevLett.103.261801,Carenza:2019pxu,Mostepanenko:2020lqe,Bhusal:2020bvx,Bloch:2021vnn,Buschmann:2021juv,Bloch:2022kjm,Lee:2022vvb,Xu:2023vfn,Wei:2023rzs,Lella:2023bfb,Gavilan-Martin:2024nlo}, compiled by AxionLimits~\cite{AxionLimits}.}
    \label{fig:LimitsProj}
\end{figure}

The sensitivity also relies on the minimal time resolution and total observation time. If the time resolution is $\Delta t\sim 1\,\text{ns}$, oscillations with $2\pi/m_\phi\lesssim 4\Delta t$ cannot be fully resolved. Therefore, the sensitivity estimation in Eq.~\ref{eq:sens} is valid only for $m_\phi\lesssim 10^{-6}\,\text{eV}$. In addition, the experiment operates for a finite duration $T_{\rm exp}$ (neglecting dead time and shutdowns). If $m_\phi\lesssim 10^6\times2\pi/T_{\rm exp}$, fewer than $10^6$ complete periods are observed, reducing the sensitivity to
\begin{align}
    f_\gamma^{-1}\sim &2.8\times 10^{-34}\,\text{GeV}^{-1}\left(\frac{m_\phi}{10^{-16}\,\text{eV}}\right)^2\left(\frac{T_{\rm syn}}{160\,\text{ns}}\right)^{1/2}\left(\frac{T_{\rm exp}}{30\,\text{day}}\right)^{-1/2},\nonumber\\
    f_g^{-1}\sim &2.7\times 10^{-34}\,\text{GeV}^{-1}\left(\frac{m_\phi}{10^{-16}\,\text{eV}}\right)^2\left(\frac{T_{\rm syn}}{160\,\text{ns}}\right)^{1/2}\left(\frac{T_{\rm exp}}{30\,\text{day}}\right)^{-1/2},\nonumber\\
    f_{\hat{m}}^{-1}\sim &1.8\times 10^{-34}\,\text{GeV}^{-1}\left(\frac{m_\phi}{10^{-16}\,\text{eV}}\right)^2\left(\frac{T_{\rm syn}}{160\,\text{ns}}\right)^{1/2}\left(\frac{T_{\rm exp}}{30\,\text{day}}\right)^{-1/2}.
\end{align}
For $m_\phi\lesssim\pi/T_{\rm exp}$, less than one full DM oscillation period is observed, which determines the minimum detectable mass. For a one-month measurement, this lower limit is approximately $8\times10^{-22}\,\text{eV}$. The idealized projected exclusion regions are plotted in Fig.~\ref{fig:LimitsProj}. The sensitivities can potentially reach $10^{-40}\text{--}10^{-20}\,\text{GeV}^{-1}$ and surpass existing constraints by several orders of magnitude for $m_\phi\lesssim 10^{-11}\,\text{eV}$.

\bigskip

Another important scenario involves an effective derivative coupling of ALPs to nucleons,
\[\mathcal{L}\supset\frac{\partial_\mu a}{f_N}\bar{N}\gamma^\mu\gamma_5 N,\]
where $N$ denotes both the proton and neutron. For the $^{57}$Fe 14.4 keV line, an analogous estimate gives
\begin{equation}
    \Delta\varphi=\frac{2v\sqrt{2\rho_{\rm DM}}}{m_a f_N}\sim 0.13\,\text{rad}\times\left(\frac{N_\gamma}{300}\right)^{-1/2},
\end{equation}
where $v$ is the velocity of the ALP, with a magnitude of $\sim 10^{-3}$. For $10^6\times2\pi/T_{\rm exp}\lesssim m_a\lesssim 10^{-6}\,\text{eV}$, we obtain
\begin{equation}
    f_N^{-1}\sim 5.7\times 10^{-6}\text{GeV}^{-1}\left(\frac{m_a}{10^{-14}\,\text{eV}}\right)^{3/2}\left(\frac{T_{\rm syn}}{160\,\text{ns}}\right)^{1/2}.
\end{equation}
For $\pi/T_{\rm exp}\lesssim m_a\lesssim 2\pi/(10^6 T_{\rm exp})$, the corresponding estimate is
\begin{equation}
    f_N^{-1}\sim 2.3\times 10^{-8}\text{GeV}^{-1}\left(\frac{m_a}{10^{-16}\,\text{eV}}\right)\left(\frac{T_{\rm syn}}{160\,\text{ns}}\right)^{1/2}\left(\frac{T_{\rm exp}}{30\,\text{day}}\right)^{-1/2}.
\end{equation}
The idealized projected exclusion region is plotted in Fig.~\ref{fig:AxionLimitsProj}. This scheme can also surpass current constraints for $m_a\lesssim 10^{-17}\,\text{eV}$.

\section{Summary}
\label{sec:summary}
In this paper, we have investigated ULDM detection through precision measurements of the amplitude and phase of time-dependent nuclear decay. We develop a time-dependent quantum-mechanical description of coherent M\"ossbauer emission in an oscillating ULDM background. Starting from the nucleus-photon interaction Hamiltonian, we derive the emitted photon state and connect its sideband and phase structure to time-domain beating of decay rate and additional oscillating phase. This framework extends emitter-absorber treatments based on instantaneous transition-energy shifts to coherent M\"ossbauer emission.

For energy-independent radiation operators and photon densities of states, pure nuclear-energy modulation leaves the total photon-count profile unchanged while imprinting an oscillating phase on the emitted photons. Quantum beats can nevertheless arise from energy-dependent emission or detection, or from direct modulation of the transition matrix elements. For the $14.4\,\text{keV}$ transition of $^{57}$Fe, the beat amplitude induced by the energy dependence of the photon radiation operator is suppressed by $m_\phi/\Delta E$. Crucially, the phase signature remains observable when the beat signal is negligible. To account for the phase of the coherent photon, we have to abandon the traditional picture of emitted photon with a single, time-varying energy, which applies only when $m_\phi$ is much smaller than the decay width $\Gamma$ and coherent effects are not relevant during nuclear decay. Instead, we solve the quantum system with time-varying Hamiltonian and derived the coherent effects caused by the sidebands.

Motivated by recent nuclear X-ray phase measurements, we propose a double-waveguide interferometer at HEPS that converts this phase modulation into a periodic displacement of interference fringes. In our setup, monochromatic X-rays pass through a double waveguide with one path filled with $^{57}$Fe M\"ossbauer source. The nuclei absorb X-rays and subsequently undergo DM-modulated coherent decay. The phase-modulated emitted photons interfere with photons from the unmodulated path, producing a periodically shifting interference pattern that serves as a DM signature. Under the idealized assumptions specified in the text, the projected sensitivities can touch down to $f^{-1}\sim10^{-40}\text{--}10^{-20}\,\text{GeV}^{-1}$ for scalar ULDM coupled to photons, gluons and quarks with $m_\phi\lesssim10^{-11}\,\text{eV}$, and $f_N^{-1}\sim10^{-12}\text{--}10^{-9}\, \text{GeV}^{-1}$ for ALPs coupled to nucleons with $m_a\lesssim10^{-17}\,\text{eV}$, surpassing existing constraints in parts of this parameter space. The findings in this paper highlight the importance of nuclear decay and precise phase resolution of high-energy photons in the field of ULDM detection, and provide new avenues to search for ULDM at synchrotron radiation facilities.

\vspace{1cm}

\noindent {\bf Acknowledgement.} \\
This work is supported in part by the National Natural Science Foundation of China (12275278) and the Institute of High Energy Physics, CAS (E6545AU810).

\bibliography{ref}

\appendix
\section{Dark Matter-Nucleus Interactions}
\label{app:DM-N}
In this appendix, we consider several DM-nucleus interactions. Couplings to photons, gluons, and quarks can all shift nuclear energy levels. Linear couplings to the DM field do not contribute to the time-averaged nuclear energies and are therefore most relevant to the modulation mechanism considered here. The general interaction Lagrangian is
\begin{equation}
    \mathcal{L}=-\sum_{q=u,d}\frac{\phi}{f_q}m_q\bar{q}q-\frac{\phi}{4f_\gamma}F_{\mu\nu}F^{\mu\nu}-\frac{\phi}{4f_g}G^a_{\mu\nu}G^{a\mu\nu},
\end{equation}
where $G^a_{\mu\nu}$ is the gluon field strength, $F_{\mu\nu}$ is the electromagnetic field strength, and $q$ denotes the quark fields.

{\bf Photon Coupling: }The DM-photon coupling can be absorbed into the normalization of the photon field,
\[
    \tilde{A}^\mu=\left(1+\frac{\phi}{f_\gamma}\right)^{1/2}A^\mu.
\]
This rescaling modifies the effective coupling between photons and charged currents:
\[
    e J_\mu A^\mu\rightarrow \left(1+\frac{\phi}{f_\gamma}\right)^{-1/2}e J_\mu \tilde{A}^\mu,
\]
where $J_\mu$ is the total current of charged particles. This is equivalent to a rescaling of elementary charge,
\[
    \tilde{e}=\left(1+\frac{\phi}{f_\gamma}\right)^{-1/2}.
\]
Consequently, the fine-structure constant acquires an effective shift in nuclear physics,
\[\alpha\rightarrow\alpha\left(1+\frac{\phi}{f_\gamma}\right)^{-1}\approx\alpha-\frac{\alpha\phi}{f_\gamma},\]
which in turn shifts nuclear electromagnetic energies. For a nucleus with $Z$ protons and $A$ nucleons, the energy shift can be estimated as~\cite{Gratta:2020hyp}
\begin{equation}
    \delta E\simeq-\frac{Z\alpha}{A^{1/3}r_0}\frac{\phi}{f_\gamma},
\end{equation}
where $r_0\approx1.2\,\text{fm}$ is the typical nucleon scale.

{\bf Gluon Coupling: }Similarly, the DM-gluon coupling shifts the QCD scale~\cite{Hees:2016gop,Campbell:2021mnu,Oswald:2021vtc,Zhang:2022ewz,Qin:2022qnk,Kobayashi:2022vsf,Sherrill:2023zah,Banerjee:2023bjc} according to
\[\Lambda_{\rm QCD}\rightarrow\Lambda_{\rm QCD}\left(1+\frac{2g}{\beta(g)}\frac{\phi}{f_g}\right).\]
In Ref.~\cite{Gratta:2020hyp,Banerjee:2024bkp}, the effect on nuclear energies are estimated by varying the one-pion exchange potential~\cite{Machleidt:2001rw}
\begin{equation}
    V_{\rm OPE}\approx\frac{g_{\pi NN}^2}{4\pi}\frac{m_\pi^2}{4m_N^2}\frac{1}{r_0}.
\end{equation}
The coupling $g_{\pi NN}$ satisfies the Goldberger-Treiman relation
\begin{equation}
    g_{\pi NN}f_\pi=g_A m_N,
\end{equation}
where $f_\pi$ is the pion decay constant and $g_A$ is the weak axial-vector coupling. QCD scaling tells us that $m_N,f_\pi\propto\Lambda_{\rm QCD}$ and $m_\pi\propto\Lambda_{\rm QCD}^{1/2}$, we therefore have $g_{\pi NN}\sim\text{constant}$ and
\begin{equation}
    \frac{\partial}{\partial\ln\Lambda_{\rm QCD}}\left(\frac{m_\pi^2}{m_N^2}\right)\simeq-\frac{m_\pi^2}{m_N^2}.
\end{equation}
These yield
\begin{equation}
    \delta V_{\rm OPE}\simeq-\frac{g_{\pi NN}^2}{4\pi}\frac{m_\pi^2}{4m_N^2}\frac{1}{r_0}\frac{2g}{\beta(g)}\frac{\phi}{f_g}.
\end{equation}
Since $\beta(g)/2g\approx -9\alpha_s/8\pi$, where $\alpha_s\simeq 5$ is the strong-interaction structure constant at the nuclear scale, we have
\begin{equation}
    \delta E\simeq-8.4\,\text{MeV}\frac{\phi}{f_g}.
\end{equation}

Because the operator $G^a_{\mu\nu}G^{a\mu\nu}$ is not invariant under renormalization scaling, some works define the gluon coupling using the beta function,
\[\mathcal{L}\supset-\frac{\phi}{f^*_g}\frac{\beta(g)}{2g}G^a_{\mu\nu}G^{a\mu\nu},\]
which is invariant under renormalization. Since $\beta(g)/2g\approx -9\alpha_s/8\pi$, the two definitions are related by
\begin{equation}
    f_g^*\simeq-\frac{9\alpha_s}{2\pi}f_g,
\end{equation}
where $\alpha_s\simeq 5$. The two definitions yield similar orders of magnitude.

{\bf Quark (Yukawa) Coupling: }A Yukawa coupling between DM and quarks shifts the quark masses and thereby the nuclear energy levels. For an isospin-symmetric coupling ($f_u=f_d=f_{\hat{m}}$), the shift of the light quark masses $\hat{m}=(m_u+m_d)/2$ is $\Delta\hat{m}/\hat{m}=\phi/f_{\hat{m}}$. This shift changes the pion mass. Its effect on nuclear energies can likewise be estimated using the one-pion-exchange potential, yielding~\cite{Banerjee:2024bkp,Zhang:2025rta}
\begin{equation}
    \delta E\simeq12.3\,\text{MeV}\frac{\phi}{f_{\hat{m}}}.
\end{equation}

In the literature of fifth force and modified gravity, an alternative convention uses the dimensionless scalar $\varphi=\sqrt{4\pi G}\phi=\phi/\sqrt{2}M_{\rm Pl}$, with the interaction Lagrangian:
\begin{equation}
    \mathcal{L}=-\varphi\left(\sum_{q=u,d}d_q m_q\bar{q}q+\frac{d_\gamma}{4}F_{\mu\nu}F^{\mu\nu}+\frac{d_g\beta(g)}{2g}G^a_{\mu\nu}G^{a\mu\nu}\right),
\end{equation}
where $G$ is the Newtonian gravitational constant and $M_{\rm Pl}$ is the reduced Planck mass. In this set of definitions, the coupling parameters are related to the definitions used in this paper by
\begin{equation}
    d_\gamma=\frac{1}{\sqrt{2}M_{\rm Pl}f_\gamma},\quad d_{\hat{m}}=\frac{1}{\sqrt{2}M_{\rm Pl}f_{\hat{m}}},\quad d_g=-\frac{2\pi}{9\alpha_s}\frac{1}{\sqrt{2}M_{\rm Pl}f_g}.
\end{equation}

Pseudoscalar axions and ALPs are also well-motivated ULDM candidates. A typical ALP--nucleon interaction is the derivative coupling:
\begin{equation}
    \mathcal{L}\supset\frac{\partial_\mu a}{f_N}\bar{N}\gamma^\mu\gamma_5 N,
\end{equation}
where $N$ stands for both the proton and neutron. This results in an {\bf ALP-Nucleon Coupling: }
\begin{equation}
    H_{\rm int}=-\frac{1}{f_N}\nabla a\cdot \mathbf{S}_N,
\end{equation}
where $\mathbf{S}_N$ is the nuclear spin. For an oscillating ALP field, the gradient is
\begin{equation}
    \nabla a=-\bv\sqrt{2\rho_{\rm DM}}\sin(\omega_a t-m_a \bv\cdot\bx+\theta),
\end{equation}
where $\bv$ is the velocity of the ALP, with a magnitude of approximately $10^{-3}$. The resulting nuclear energy shift is
\begin{equation}
    \delta E\simeq m_a v S_z\frac{\phi}{f_N}.
\end{equation}
The energy difference $\Delta E$ during the transition is shifted to
\begin{equation}
    \Delta E+\frac{m_a v\Delta S_z}{f_N}\frac{\sqrt{2\rho_{\rm DM}}}{m_a}\sin(m_a t+\theta).
\end{equation}
This breaks the degeneracy of the z-axis nuclear spin $S_z$ and makes the resulting interference pattern a classical superposition of multiple interference patterns. For an order-of-magnitude estimate, we consider only the $\Delta S_z=1$ transition in the main text.

\end{document}